\documentclass[conference]{IEEEtran}

\usepackage{amsmath,amssymb}
\usepackage{booktabs}
\usepackage{multirow}
\usepackage{algorithm}
\usepackage{algpseudocode}
\usepackage{graphicx}
\usepackage{xcolor}
\usepackage{url}
\usepackage{hyperref}
\usepackage{xspace}

\IEEEoverridecommandlockouts

\newcommand{\method}{\texttt{SMT-LRGuard}\xspace}
\newcommand{\R}{\mathbb{R}}
\newtheorem{theorem}{Theorem}
\newtheorem{corollary}[theorem]{Corollary}

\begin{document}

\title{SMT-Guided Low-Rank Defense Against Data Poisoning in Vertical Federated Learning}

\author{
\IEEEauthorblockN{
Qingchong Zhu\IEEEauthorrefmark{1},
Mingyang Xue\IEEEauthorrefmark{1},
Sirui Li\IEEEauthorrefmark{1},
Ruibin Bai\IEEEauthorrefmark{1}, and
Yanwen Mao\IEEEauthorrefmark{1}\thanks{Corresponding author: Yanwen.Mao@nottingham.edu.cn}
}

\IEEEauthorblockA{
\IEEEauthorrefmark{1}School of Computer Science, University of Nottingham Ningbo China, Ningbo, China\\
Emails: \{Qingchong.ZHU, scymx3, scysl14, Ruibin.BAI, Yanwen.Mao\}@nottingham.edu.cn
}

}

\maketitle

\begin{abstract}
Vertical federated learning (VFL) enables organizations holding disjoint feature sets for common samples to train a joint model without exposing raw features. This feature-partitioned protocol also creates a distinctive attack surface: a malicious client can poison its uploaded embeddings while preserving clean-test accuracy, implanting a backdoor in the server model. We propose \method, an algorithm that detects and repairs poisoned client-sample embeddings during VFL training. Its premise is that a batch of benign embeddings has low effective rank, while the attacks considered here create sparse row outliers with components outside the benign subspace. \method formulates poisoned-row selection as a bounded Boolean search problem solved with a Satisfiability Modulo Theory (SMT) solver, scores each candidate by a cardinality-penalized residual singular-value tail, and repairs detected rows by Gaussian perturbation followed by projection onto the recovered low-rank subspace. We prove exact support recovery under bounded noise and an explicit separation margin, bound subspace and repair errors, and characterize the protection provided by gradient masking. In the reported MNIST and Human Activity runs, \method reduces final attack success rate from 95.89\% to 43.44\% and from 62.02\% to 39.78\%, respectively, while final cumulative poisoned-row recall reaches 93.67\% and 86.93\%.
\end{abstract}

\begin{IEEEkeywords}
vertical federated learning, data poisoning, backdoor defense, SMT solving, low-rank subspace, anomaly detection
\end{IEEEkeywords}

\section{Introduction}

Federated learning allows multiple parties to train a model while keeping data decentralized \cite{kairouz2021advances}. In vertical federated learning (VFL), parties share the same sample identities but own disjoint feature subsets \cite{yang2019federated,liu2022vfl}. A typical neural VFL pipeline asks each client to transform its local features into an embedding; the active party or server concatenates these embeddings, computes the prediction loss, and propagates gradients back to the clients. This design is natural for cross-organization scenarios such as finance, advertising, and health analytics, where joining raw feature tables is infeasible or prohibited.

The same design makes poisoning attacks hard to diagnose. The server observes intermediate embeddings rather than raw client features, and a malicious client can perturb only its own uploaded representation. Recent work has shown that backdoor attacks in VFL and vertical split learning can be effective even when the adversary lacks labels or server-model parameters \cite{bai2023villain,naseri2023badvfl,xuan2023practical}. In practice, the defender must decide whether a batch of embeddings contains poisoned client-sample pairs, detect them, and suppress their training effect without blocking benign clients.

This paper proposes \method, an embedding-level defense for VFL poisoning. The method is motivated by an empirical structure: for a mini-batch, client embedding matrices often have low effective rank. The vertically stacked embeddings can therefore be approximated by a low-rank matrix, while the attacks considered here introduce sparse client--sample rows with unusually large off-subspace components. We cast defense as a row-sparse outlier detection problem over the stacked batch matrix.

\begin{figure}[t]
\centering
\begin{minipage}[t]{0.485\columnwidth}
    \centering
    \includegraphics[width=\linewidth]{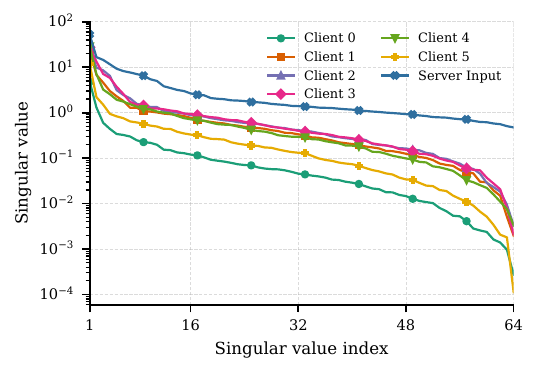}
    \vspace{-1.2ex}
    \scriptsize (a) MNIST, epoch 10
\end{minipage}
\hfill
\begin{minipage}[t]{0.485\columnwidth}
    \centering
    \includegraphics[width=\linewidth]{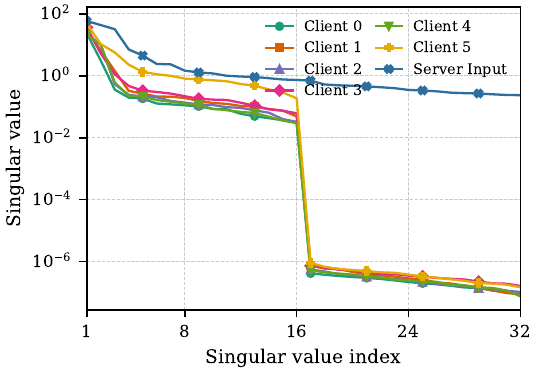}
    \vspace{-1.2ex}
    \scriptsize (b) HAR, epoch 5
\end{minipage}
\vspace{0.2ex}
\caption{Singular-value spectra of the six client embedding matrices and server input on (a) MNIST and (b) HAR.}
\label{fig:singular-values}
\label{fig:singular-values-har}
\end{figure}

We verify this structure on both six-client benchmarks used in our experiments. Each mini-batch has 64 samples; MNIST clients upload 64-dimensional embeddings, whereas Human Activity Recognition (HAR) clients upload 32-dimensional embeddings. For a clean epoch-10 MNIST batch, Fig.~\ref{fig:singular-values}(a) shows that the client matrices need only 2--4 directions to retain 95\% of their energy, while the concatenated server input needs 9 out of 64. The concentration is stronger in the clean epoch-5 HAR batch in Fig.~\ref{fig:singular-values-har}(b): each $64\times32$ client matrix needs only 1--2 directions, and the server input reaches 98.53\% cumulative energy at rank 3. Table~\ref{tab:svd-rank} compares the corresponding effective ranks and retained energies.

\begin{table}[t]
\centering
\scriptsize
\caption{Effective ranks and retained energy at the 95\% threshold for clean MNIST and HAR embedding matrices.}
\label{tab:svd-rank}
\label{tab:svd-rank-har}
\setlength{\tabcolsep}{5pt}
\renewcommand{\arraystretch}{0.94}
\begin{tabular}{@{}lcc@{\hspace{2em}}lcc@{}}
\toprule
\multicolumn{3}{c}{MNIST, Epoch 10} & \multicolumn{3}{c}{HAR, Epoch 5} \\
\cmidrule(lr){1-3}\cmidrule(lr){4-6}
Embedding & Rank & Energy (\%) & Embedding & Rank & Energy (\%) \\
\midrule
Client 0 & 2 & 95.18 & Client 0 & 1 & 98.22 \\
Client 1 & 3 & 95.33 & Client 1 & 2 & 99.72 \\
Client 2 & 4 & 95.96 & Client 2 & 2 & 99.91 \\
Client 3 & 4 & 95.84 & Client 3 & 1 & 97.82 \\
Client 4 & 2 & 95.56 & Client 4 & 2 & 99.90 \\
Client 5 & 3 & 96.35 & Client 5 & 2 & 98.20 \\
Server Input & 9 & 95.05 & Server Input & 3 & 98.53 \\
\bottomrule
\end{tabular}
\end{table}

Unlike continuous relaxations such as robust PCA (RPCA), \method uses an SMT solver to search directly over Boolean row-selection variables under a cardinality bound. Each candidate suspicious set is scored by the rank-$r$ approximation residual of the remaining rows plus a penalty for the number of flagged rows. The best-scoring suspicious rows are randomized with Gaussian noise and returned to the estimated benign subspace by projection; a backward mask prevents those rows from updating the corresponding client encoders. The defense operates on embeddings already visible to the server and requires neither raw client features nor an auxiliary representation model. In addition, it integrates seamlessly into existing workflows, necessitating no modifications to the network architecture, framework, or loss functions. Since each stacked row maps back to a client id and a local batch index, detections can also be aggregated for client-level auditing.

Our contributions are as follows:
\begin{itemize}
    \item To our knowledge, we make the first use of an SMT solver for embedding-level poisoning defense in VFL, designing an SMT-guided sparse row search that combines exact Boolean constraints with numerical low-rank scoring.
    \item We design the defense to be training-free, requiring no detector pre-training or auxiliary representation model.
    \item We integrate detection, repair, and gradient masking into a neural VFL training procedure without modifications to the original network architecture, framework, or loss functions.
    \item We prove support recovery and bound repair, prediction, and gradient effects under explicit conditions.
    \item We evaluate the method against RPCA, autoencoder filtering, and dropout baselines on MNIST and Human Activity VFL backdoor benchmarks.
\end{itemize}

\section{Related Work}

\textbf{Vertical federated learning.}
Federated machine learning is commonly categorized by how data are partitioned across parties \cite{yang2019federated,kairouz2021advances}. VFL addresses the feature-partitioned case where parties share sample identities but hold different attributes \cite{liu2022vfl}. This setting has motivated protocols for secure training and inference, but it also gives the server only partial control over the complete model because passive parties own the bottom models that produce embeddings.

\textbf{Backdoor attacks in VFL.}
Backdoors were first studied extensively in centralized and horizontal federated learning, where malicious training behavior can implant attacker-chosen predictions while preserving clean accuracy \cite{bagdasaryan2020backdoor}. VFL-specific attacks exploit the fact that malicious parties can perturb uploaded embeddings without owning labels or the server model. VILLAIN studies vertical split learning backdoors with label inference and additive triggers \cite{bai2023villain}; BadVFL and related attacks show that practical VFL backdoors can succeed under limited attacker knowledge \cite{naseri2023badvfl,xuan2023practical}. Earlier work established backdoor injection and mitigation in feature-partitioned collaborative learning without label access \cite{liu2020backdoor}; LR-BA subsequently showed that a malicious party can use locally generated latent representations to implant a VFL backdoor \cite{gu2023lrba}.

\textbf{Satisfiability modulo theories (SMT).} SMT extends Boolean satisfiability (SAT) by allowing a solver to combine logical decisions with constraints from theories such as linear arithmetic, bit-vectors, arrays, and equality. Its conflict-driven search and theory propagation can rule out infeasible partial assignments before full candidates are constructed, which has made SMT effective for combinatorial tasks including program verification, test generation, planning, and constrained configuration \cite{demoura2008z3}. In security, Shoukry et al. \cite{shoukry2017secure} provided the foundational application of SMT to secure state estimation for cyber-physical systems under sensor attacks, jointly identifying compromised sensors and estimating the system state. Other influential security applications include SAGE's SMT-assisted whitebox fuzzing for vulnerability discovery \cite{godefroid2012sage} and AEG's symbolic constraint solving for automatic exploit generation \cite{avgerinos2011aeg}. Within VFL security, in contrast with continuous anomaly detectors, our setting requires a discrete choice of which embedding rows to remove while respecting a poisoning budget and optional coherence constraints. To our knowledge, \method is the first VFL poisoning defense to apply SMT to this constrained row-support search, using low-rank residuals to score the feasible supports proposed by the solver.

\textbf{Backdoor defenses in VFL.}
Recent defenses are beginning to specialize to the VFL setting. Liu et al.'s RVFR \cite{liu2021rvfr} uses feature-subspace recovery and RPCA to sanitize VFL models against a wide range of backdoor attacks. Lai et al. \cite{10.1145/3583780.3615106} propose VFedAD, an information-theoretic anomaly detection framework that leverages contrastive learning and cross-client prediction to flag poisoned samples. However, VFedAD requires a contrastive learning phase and modifies the overall training framework. Chen et al. \cite{10623031} evaluate a server-side deep autoencoder (DAE) filter for removing outlier embeddings, showing that DAE defense can remove blatant poisons. Compared with these defenses, \method\ requires no auxiliary representation model: it inserts an SMT-guided low-rank row search and perturb-and-project repair between embedding upload and the ordinary server loss without changing the overall architecture or the training protocol.

\textbf{Low-rank anomaly detection.}
RPCA decomposes an observed matrix into low-rank and sparse components and has become a standard tool for corruption recovery \cite{candes2011rpca}. Autoencoders have also been used for reconstruction-based anomaly detection \cite{zhou2017rdae}. \method\ differs by treating the corruption support as row sparse and by searching over discrete support variables with an SMT solver rather than relying only on a continuous relaxation or learned reconstruction model.

\section{Background and Threat Model}

\subsection{Vertical Federated Learning}
Consider $M$ clients that hold vertically partitioned features for the same sample set. For sample $i$, client $m$ owns $x_i^{(m)}$ and computes an embedding through its local model $f_m(\cdot; \theta_m)$
\begin{equation}
    h_i^{(m)} = f_m(x_i^{(m)}; \theta_m) \in \R^d.
\end{equation}
The server receives $\{h_i^{(m)}\}_{m=1}^M$, concatenates them, and predicts the label $\hat{y}_i$ through the server-side model $g(\cdot; \theta_s)$:
\begin{equation}
    \hat{y}_i = g([h_i^{(1)};\ldots;h_i^{(M)}]; \theta_s).
\end{equation}
Let $\theta = \{\theta_1, \dots, \theta_M, \theta_s\}$ denote the collective set of all model parameters. Given a dataset of $N$ samples, the active party computes and minimizes the supervised loss
\begin{equation}
  \min_{\theta} \frac{1}{N} \sum_{i=1}^{N} \ell(\hat{y}_i, y_i)
\end{equation}
and sends gradients back to each client embedding. The clients update their local models using these gradients.

\subsection{Backdoor Poisoning in VFL}
We study a malicious-client setting known as the backdoor attack. This threat model follows VFL and vertical split-learning backdoor studies in which a malicious passive party modifies its uploaded embeddings with an additive trigger while preserving the ordinary training protocol \cite{bai2023villain,naseri2023badvfl,qiu2026hijack}. In this setting, the attacker selects a target label and, after the model begins to learn useful representations, injects a fixed embedding-space trigger into the malicious client's representation for a subset of target-label training samples. This can be implemented as an additive perturbation
\begin{equation}
\tilde{h}_i^{(a)} = h_i^{(a)} + \delta.
\end{equation}
or by replacing the uploaded embedding with a trigger pattern. At inference time, the same trigger mechanism is applied to non-target samples, and the attack succeeds when the server predicts $y_t$. This is a clean-label embedding-space backdoor: the target training labels are unchanged, and clean accuracy can remain close to that of the benign model.

\subsection{Defender Capabilities}
The defender is the VFL server. It observes client embeddings for each mini-batch and labels through the ordinary active-party protocol, but \method's detection step uses only embeddings. The defender does not inspect raw client features and does not assume prior knowledge of the trigger. The goal is to reduce attack success rate (ASR) while preserving clean test accuracy.

\section{Low-Rank Poisoning Model}

Let a mini-batch contain $B$ aligned samples from $M$ clients. We stack the uploaded embeddings row-wise:
\begin{equation}
    X =
    \begin{bmatrix}
    H^{(1)}\\
    \vdots\\
    H^{(M)}
    \end{bmatrix}
    \in \R^{MB \times d},
    \quad
    H^{(m)} =
    \begin{bmatrix}
    h_1^{(m)}\\
    \vdots\\
    h_B^{(m)}
    \end{bmatrix}.
\end{equation}

\begin{figure*}[t]
    \centering
    \includegraphics[width=0.9\textwidth]{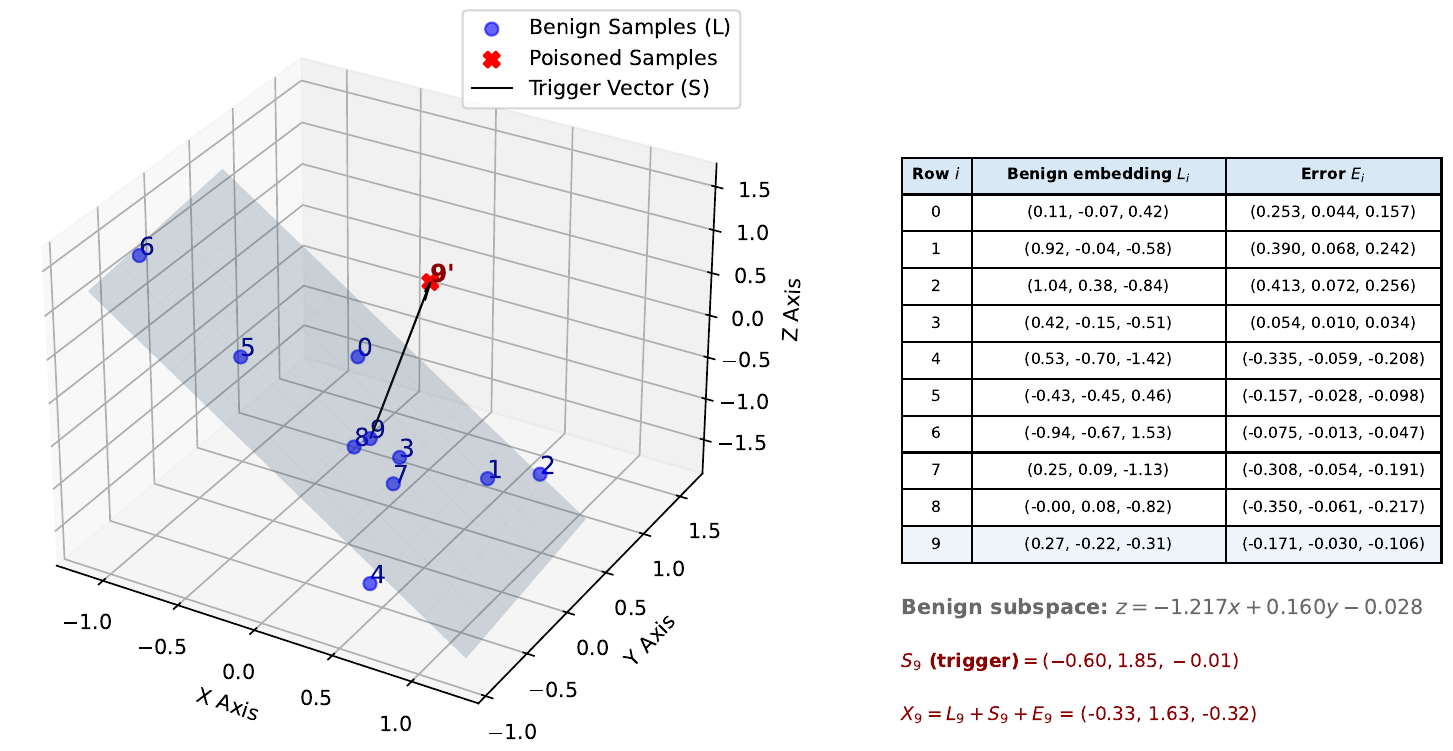}
    \caption{Geometric illustration of the low-rank poisoning model in a three-dimensional ambient space. Benign samples lie in a two-dimensional low-rank subspace (the plane), while the trigger vector moves a poisoned sample off that subspace. The panel at right lists the true $L_i$ coordinates, the errors $E_i$, the row-sparse trigger $S_9$, and the resulting poisoned embedding $X_9$.}
    \label{fig:low-rank-model-example}
\end{figure*}

The defense assumes the observed matrix can be approximated as
\begin{equation}
    X = L + S + E,
\end{equation}
where $L$ is low rank, $S$ is row sparse, and $E$ is ordinary training noise. Figure~\ref{fig:low-rank-model-example} gives a three-dimensional example, the benign samples occupy a two-dimensional subspace, whereas adding a trigger vector moves a poisoned sample off that subspace. A poisoned client-sample pair therefore contributes a nonzero row of $S$. This model differs from entry-wise RPCA: poisoning is localized to entire uploaded embeddings, so row-level support is the relevant object.

Given a candidate suspicious set $I \subseteq \{1,\ldots,MB\}$, let $X_{\bar{I}}$ be the matrix after removing those rows. Define its rank-$r$ residual and the candidate score as
\begin{equation}
\begin{aligned}
    \rho_r(A)
    &:= \left(\sum_{j>r}\sigma_j^2(A)\right)^{1/2},\\
    \mathcal{L}_{\lambda}(I)
    &:= \rho_r(X_{\bar{I}}) + \lambda |I|.
\end{aligned}
    \label{eq:loss}
\end{equation}
By the Eckart--Young characterization, $\rho_r(A)$ is the Frobenius distance from $A$ to the set of rank-at-most-$r$ matrices. Thus, the first term rewards removal sets whose complement is low rank, while the second prevents the degenerate choice of flagging every row and selects the smallest explanatory support. The rank $r$ is estimated from the singular spectrum using an energy threshold and a singular-value-gap heuristic. The parameter $\lambda$ has the same scale as $\rho_r$; Section~\ref{sec:theory} gives a sufficient interval in terms of batch noise and separation. This interval is an identifiability condition rather than a directly observable tuning rule because the true support is unknown. The empty set is retained so that a benign batch need not produce an alarm.

\section{\method}
\begin{figure}[t]
  \centering
  \includegraphics[width=\columnwidth]{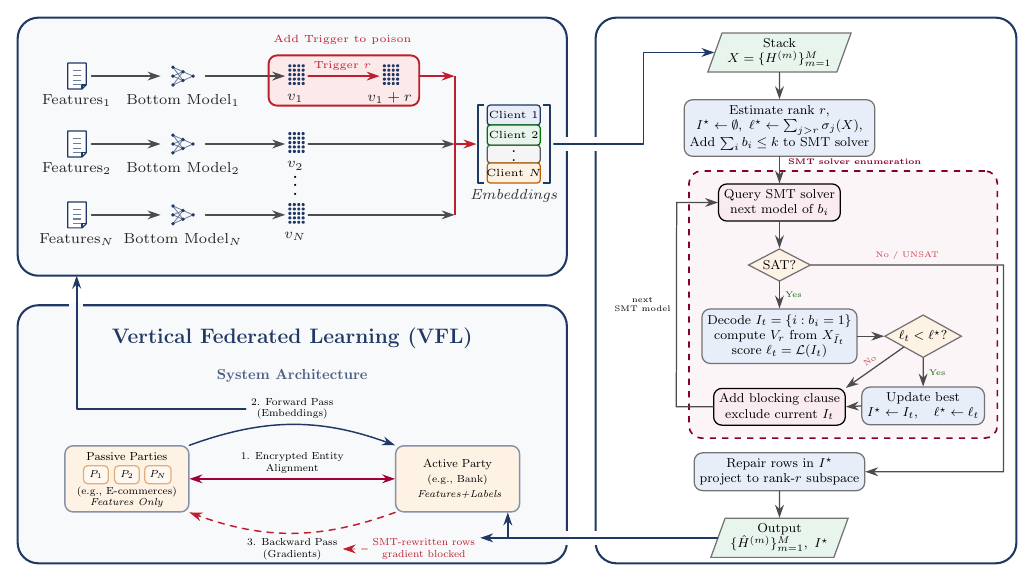}
  \caption{Overview of \method. \emph{(top-left)} A malicious client injects an adversarial feature $r$ into its embedding $v_1$, poisoning the stacked embedding matrix $X$. \emph{(bottom-left)} The general VFL pipeline: parties share sample identities with disjoint features, the active party holds the labels, and gradients are propagated back; \method\ masks the gradients of the repaired rows. \emph{(right)} SMT-guided row search: an SMT solver enumerates candidate poisoned-row supports $I_t$ under the budget $\sum_i b_i \leq k$; each candidate is scored by the low-rank residual, and the best support $I^\star$ is perturbed and projected onto the rank-$r$ benign subspace.
  \label{fig:main}}
\end{figure}

The overall algorithm is shown in Algorithm~\ref{alg:smt}.

\subsection{SAT/SMT Solvers in Brief}
Boolean satisfiability (SAT) asks whether there exists an assignment to Boolean variables that satisfies a set of logical constraints. Satisfiability modulo theories (SMT) generalizes SAT by combining Boolean search with background theories such as arithmetic, bit-vectors, arrays, and equality reasoning. Modern SMT solvers, such as Z3 \cite{demoura2008z3}, can therefore reason over discrete decisions while enforcing symbolic constraints such as cardinality bounds or equality relations.

In this work, the solver is not used to train a neural network or optimize singular values directly. Instead, it serves as a constrained search engine over possible poisoned-row supports. Each Boolean variable represents whether one uploaded embedding row is suspicious; the SMT constraints encode the defense assumptions, such as a limited poisoning budget and optional coherence between similar rows. This separates the discrete security question, which rows could be malicious, from the numerical low-rank scoring used to rank solver-generated candidates.

\subsection{SMT-Guided Row Search}
The exact minimization of \eqref{eq:loss} over all row subsets is combinatorial. \method introduces Boolean variables $b_i \in \{0, 1\}$ indicating whether row $i$ is suspicious and asks an SMT solver to enumerate feasible candidates under a poisoning budget:
\begin{equation}
    \sum_i b_i \leq k.
\end{equation}
The implementation uses Z3 \cite{demoura2008z3}. Numerical SVD computations are not encoded into the solver. Instead, Z3 provides satisfying Boolean assignments, and the training code evaluates each assignment using \eqref{eq:loss}. After evaluating a candidate, a blocking clause excludes that complete assignment before invoking Z3 again. Search stops when the solver becomes unsatisfiable or a fixed iteration budget is reached.

For a ten-row example as shown in Figure~\ref{fig:low-rank-model-example}, setting $k=1$ asks the solver to consider whether at most one row should be excluded as suspicious. Each satisfying assignment therefore represents either no flagged row or one particular flagged row. The numerical score then identifies the exclusion that leaves the remaining rows most consistent with a low-rank benign embedding space. The Boolean query is
\begin{equation}
    b_i \in \{0,1\},\qquad \sum_{i=0}^{9} b_i \leq 1.
    \label{eq:smt-example}
\end{equation}
The solver enumerates the empty support and ten singleton supports. For each Boolean assignment, the score is computed by \eqref{eq:loss}. Since row $9$ is the only point shown off the benign plane, the illustrative instance assumes
\begin{equation}
    \mathcal{L}_{\lambda}(\{9\})
    < \min\!\left\{\mathcal{L}_{\lambda}(\emptyset),
    \min_{0\leq i\leq 8}\mathcal{L}_{\lambda}(\{i\})\right\}.
    \label{eq:smt-example-margin}
\end{equation}
After all feasible candidates have been scored, the reported candidate is therefore $b_9=1$ and $b_i=0$ for every $i\neq 9$ and $I^\star = \{9\}$.

To reduce implausible candidates and the search space, \method adds a spatial-coherence heuristic. It computes pairwise cosine similarities between row-normalized embeddings and estimates a high-similarity threshold from the median absolute deviation. If two rows of indices $i$ and $j$ are extremely similar, their Boolean variables are constrained to be equal by $b_i = b_j$. This nudges the solver toward coherent row supports when a trigger creates repeated embedding patterns. As proposed by He et al. \cite{he2024splitnnbackdoor}, alternative abnormality heuristics can assess the magnitude of each embedding coordinate or the norm of the embedding vector.

\subsection{Perturb-and-Project Repair}
After the best suspicious set $I^\star$ is selected, \method adds Gaussian perturbation to each flagged row and projects the result onto the recovered low-rank subspace. Let $P^\star=V_rV_r^\top$ be the rank-$r$ right-singular projector computed from $X_{\bar I^\star}$. Then for each flagged row $i \in I^\star$
\begin{equation}
  \begin{gathered}
    z_i = x_i + \epsilon_i,\quad
    \epsilon_i \sim \mathcal{N}(0,\tau^2 I_d),\\
    \hat{x}_i = z_i P^\star.
  \end{gathered}
  \label{eq:repair}
\end{equation}
Here, $x_i$ is the original uploaded embedding and $z_i$ is a randomly perturbation of that embedding. The final repaired row $\hat{x}_i$ is obtained by projecting $z_i$ onto the subspace estimated from the unflagged rows, thereby retaining its benign low-rank component while discarding components orthogonal to that subspace. Unflagged rows are left unchanged.

\begin{algorithm}[t]
\caption{\method\ for one VFL mini-batch}
\label{alg:smt}
\begin{algorithmic}[1]
\Require Embeddings $\{H^{(m)}\}_{m=1}^M$, budget $k$, limit $T$, $\lambda$, $\tau$
\Ensure Repaired embeddings $\{\hat{H}^{(m)}\}_{m=1}^M$, suspicious set $I^\star$
\State Stack $X \gets [H^{(1)};\ldots;H^{(M)}]$
\State Estimate rank $r$ from singular values of $X$
\State Create Boolean variables $b_1,\ldots,b_{MB}$
\State Add SMT constraint $1 \leq \sum_i b_i \leq k$
\State Add spatial-coherence constraints $b_i=b_j$ for highly similar row pairs (Optional)
\State $I^\star \gets \emptyset$, $\ell^\star \gets \rho_r(X)$, $P^\star \gets$ top-$r$ projector of $X$
\For{$t=1$ to $T$}
    \If{SMT solver is unsatisfiable}
        \State \textbf{break}
    \EndIf
    \State Decode candidate $I_t=\{i:b_i=1\}$
    \State Compute $\rho_r(X_{\bar{I}_t})$ and its top-$r$ projector $P_t$
    \State $\ell_t \gets \rho_r(X_{\bar{I}_t})+\lambda|I_t|$
    \If{$\ell_t < \ell^\star$}
        \State $I^\star \gets I_t$, $\ell^\star \gets \ell_t$, $P^\star \gets P_t$
    \EndIf
    \State Add blocking clause excluding $I_t$
\EndFor
\State Add Gaussian noise with scale $\tau$ to rows in $I^\star$
\State Project perturbed rows in $I^\star$ using $P^\star$
\State Split repaired $X$ back into $\{\hat{H}^{(m)}\}_{m=1}^M$
\State Register zero-gradient masks for repaired rows
\State Compute the server loss and backpropagate through the masks
\end{algorithmic}
\end{algorithm}

Projection removes components orthogonal to the estimated benign subspace; the Gaussian term adds stochasticity against exact reuse of a deterministic trigger, at a distortion cost quantified in Theorem~\ref{thm:repair}. Support selection, SVD, and repair are treated as stop-gradient server operations. After splitting the repaired matrix back into per-client mini-batches, the server registers a backward mask that zeros each flagged embedding gradient \emph{before} it propagates through the corresponding client encoder. Editing an embedding gradient only after backpropagation would not change an already-computed parameter gradient.

\section{Theoretical Guarantees}
\label{sec:theory}

We give deterministic guarantees for detection and repair. Let $n=MB$, let $X^0=L+S$ denote the noiseless matrix, and let $\Omega=\operatorname{supp}_{\rm row}(S)$ with $1\leq s=|\Omega|\leq k$. Let $\mathcal{F}$ contain the empty set and all supports allowed by the cardinality and optional coherence constraints, and assume $\Omega\in\mathcal{F}$. The chosen rank satisfies $\operatorname{rank}(L)\leq r$. Define the row-identifiability margin
\begin{equation}
 \gamma:=
 \min_{\substack{I\in\mathcal{F}:\,\Omega\not\subseteq I}}
 \frac{\rho_r(X^0_{\bar I})}{|\Omega\setminus I|}.
 \label{eq:margin}
\end{equation}
The structural condition $\gamma>0$ says that leaving any poisoned row among the putatively clean rows forces a nonzero rank-$r$ residual. It is necessary in spirit: a corruption that preserves the same rank-$r$ model cannot be identified from low-rank geometry alone.

\begin{theorem}[Stable support recovery]
\label{thm:support}
Suppose that
\[
X=L+S+E,\qquad \|E\|_F\le\varepsilon,
\]
and that the margin in \eqref{eq:margin} satisfies \(\gamma>3\varepsilon\). If the regularization parameter \(\lambda\) obeys
\begin{equation}
    \varepsilon<\lambda<\gamma-2\varepsilon,
    \label{eq:lambda-range}
\end{equation}
then \(\Omega\) is the unique minimizer of \(\mathcal{L}_\lambda(I)\) over \(I\in\mathcal{F}\). Equivalently,
\[
\;\Omega=\arg\min_{I\in\mathcal{F}}\mathcal{L}_\lambda(I),\;
\]
and the minimizer is unique.

In particular, in the noiseless case \(E=0\), the same conclusion holds for every \(0<\lambda<\gamma\), yielding exact recovery of the set of poisoned rows.
\end{theorem}

\begin{corollary}[No false alarms in the model]
\label{cor:benign}
If $S=0$, $\operatorname{rank}(L)\leq r$, $\|E\|_F\leq\varepsilon$, and $\lambda>\varepsilon$, then $I=\emptyset$ is the unique minimizer of \eqref{eq:loss} over $\mathcal F$.
\end{corollary}

\begin{corollary}[SMT realization]
\label{cor:smt}
The blocking-clause search never evaluates the same Boolean support twice. If it runs until exhaustion, or if it enumerates $\Omega$ before reaching $T$, Algorithm~\ref{alg:smt} returns $I^\star=\Omega$ under Theorem~\ref{thm:support}. The empty support is scored during initialization, while the SMT solver enumerates only nonempty supports; exhaustion therefore requires at most
\begin{equation}
    \sum_{j=1}^{k}\binom{n}{j}
\end{equation}
SMT models, and optional coherence constraints can only reduce this number.

SMT solvers are designed for precisely this kind of discrete, constraint-bounded search: Boolean propagation, theory reasoning, and conflict learning prune partial assignments that cannot satisfy the encoded restrictions. Together with the blocking clauses, these mechanisms direct numerical scoring to distinct feasible supports rather than repeatedly exploring the same candidate. The stated global guarantee applies when the feasible supports are exhaustively enumerated.
\end{corollary}

Support recovery also gives a direct repair guarantee. Assume for this result that $\operatorname{rank}(L)=\operatorname{rank}(L_{\bar\Omega})=r$, so the uncorrupted rows span the benign row space. Let $P$ be its orthogonal projector, let $\widehat P=P^\star$ be the projector recovered from $X_{\bar\Omega}$, and write $\eta=\|\widehat P-P\|_2$. For a poisoned row write $x_i=l_i+s_i+e_i$, where $l_iP=l_i$.

\begin{theorem}[Perturb-and-project repair]
\label{thm:repair}
Let $\hat x_i$ denote the repaired data point obtained from the repair procedure in \eqref{eq:repair}, and let $\widehat P$ be the estimated orthogonal projector onto the recovered benign low-rank subspace, so that $I_d-\widehat P$ projects onto its orthogonal (poisoned) complement. Write $\Omega$ for the set of poisoned rows and $\bar\Omega$ for its complement, and let
\[
q:=\|E_{\bar\Omega}\|_2
\]
be the spectral norm of the noise restricted to the clean rows. Let $\eta$ denote the subspace distance between the recovered benign subspace and the true one, and let $\sigma_r(L_{\bar\Omega})$ be the $r$-th (smallest nonzero) singular value of the clean low-rank component on $\bar\Omega$.

Then the following hold.

\begin{enumerate}
\item[\textnormal{(i)}] \textbf{Deterministic annihilation of the poisoned direction.}
For every $i\in I^{\star}$, the repaired point satisfies
\[
\hat x_i\,(I_d-\widehat P)=0
\]
deterministically, i.e., without any probabilistic assumption: the component of $\hat x_i$ along the estimated poisoned direction is removed exactly.

\item[\textnormal{(ii)}] \textbf{Subspace recovery bound.}
The subspace error obeys
\begin{equation}
\eta\;\le\;\min\!\left\{1,\ \frac{2q}{\sigma_r(L_{\bar\Omega})}\right\}.
\label{eq:subspace-bound}
\end{equation}
In particular, $\eta\to 0$ as $q\to 0$: in the noiseless case the recovered subspace is exact.

\item[\textnormal{(iii)}] \textbf{Per-point reconstruction bound.}
Fix any $\delta\in(0,1)$. With probability at least $1-\delta$ over the independent Gaussian repair perturbation of strength $\tau$, every repaired point satisfies
\begin{equation}
\begin{aligned}
 \|\hat x_i-l_i\|_2
 \le {}& \|s_iP\|_2
 +\eta\bigl(\|l_i\|_2+\|s_i\|_2\bigr)+\|e_i\|_2\\
 &+\tau\!\left(\sqrt r+\sqrt{2\log(1/\delta)}\right).
\end{aligned}
\label{eq:repair-bound}
\end{equation}
The four terms account, respectively, for the residual trigger signal, the cross-term induced by subspace misestimation, the original noise, and the energy injected by the repair perturbation.

\item[\textnormal{(iv)}] \textbf{Ideal case.}
If the recovered subspace is exact ($\eta=0$), the noise vanishes ($E=0$), and the trigger is orthogonal to the benign subspace, then
\[
\mathbb{E}\|\hat x_i-l_i\|_2^2=\tau^2r .
\]
Thus the reconstruction error is due solely to the repair perturbation; in particular, for $\tau=0$ the benign embedding is recovered exactly, $\hat x_i=l_i$.
\end{enumerate}
\end{theorem}

The term $\|s_iP\|_2$ makes the scope explicit: projection removes the off-subspace component of a trigger, whereas a trigger lying entirely in the benign subspace is indistinguishable by low-rank information alone. For a simultaneous bound on all $s$ repaired rows, replace $\delta$ in \eqref{eq:repair-bound} by $\delta/s$ and apply a union bound.

\begin{corollary}[Downstream prediction stability]
\label{cor:prediction}
Let $G_c(u)$ be server logit $c$, suppose every logit is $K$-Lipschitz for $K>0$, and let a benign server input $u_i$ have predicted class $y_i$ and logit margin $m_i=G_{y_i}(u_i)-\max_{c\neq y_i}G_c(u_i)>0$. If its repaired input satisfies $\|\hat u_i-u_i\|_2<m_i/(2K)$, then the server prediction remains $y_i$. Thus, combining the blockwise bounds in \eqref{eq:repair-bound} gives a sufficient condition for a repaired sample to retain its benign prediction.
\end{corollary}

\section{Experimental Setup}

\subsection{Datasets and VFL Models}
We evaluate on two vertically partitioned benchmarks. The first is MNIST \cite{lecun1998gradient}. Each $28 \times 28$ image is flattened to 784 features and evenly partitioned across $M=6$ clients. Each client uses a two-layer multilayer perceptron with a 128-dimensional hidden layer, ReLU, dropout rate 0.1, and a 64-dimensional output embedding. The server concatenates the six embeddings and applies a three-layer classifier with hidden dimensions 256 and 128. MNIST models are trained for 10 epochs using SGD with learning rate 0.001, momentum 0.9, and batch size 64.

The second benchmark is the UCI Human Activity Recognition (HAR) dataset \cite{anguita2013har}, which contains 561 smartphone-sensor features and six activity classes. We split features into six clients by sensor-feature groups. Each client uses a lightweight Transformer encoder with 16-dimensional token projections, one Transformer encoder layer, and a 32-dimensional output embedding. The server concatenates the six client embeddings into a 192-dimensional input and uses a multilayer classifier with hidden dimensions 128 and 64. HAR models are trained for 15 epochs using Adam with learning rate 0.001 and batch size 64.

\subsection{Attack Configuration}
For MNIST, the malicious party is client 0. A fixed Gaussian trigger vector in $\R^{64}$ is added to selected target-label embeddings. Poisoning starts at epoch 4 and is applied to label-5 training samples with probability 0.5. ASR is evaluated by applying the trigger to test samples from all non-target classes and measuring the percentage classified as label 5.

For HAR, the malicious party is also client 0. The target class is WALKING. A fixed Gaussian trigger in $\R^{32}$ with scale 3 replaces the malicious client's embedding for selected WALKING samples. Poisoning starts at epoch 4 and is applied with probability 0.3. ASR is evaluated by injecting the trigger into non-WALKING test samples and measuring the percentage classified as WALKING.

For the perturb-and-project repair, we set the Gaussian scale $\tau$ to the same magnitude as the corresponding trigger: $\tau=1$ for MNIST's unit-scale Gaussian trigger and $\tau=3$ for HAR's scale-3 trigger. This keeps the repair randomization commensurate with the perturbation used by the attack.

\subsection{Baselines and Metrics}
We compare \method with three baseline defenses that preserve the core network architecture and training procedure:
\begin{itemize}
    \item \textbf{RPCA}: low-rank plus sparse decomposition based on robust PCA principles \cite{candes2011rpca}.
    \item \textbf{Autoencoder}: reconstruction-based embedding anomaly filtering, following the common use of autoencoders for anomaly detection \cite{10623031,zhou2017rdae}.
    \item \textbf{Dropout}: activation regularization based on dropout and normalization, which can reduce the model’s memorization of specific patterns, namely the trigger, as proposed in \cite{qiu2026hijack}.
\end{itemize}
We report clean test accuracy and attack success rate (ASR). ASR is lower-is-better; accuracy is higher-is-better. To assess detection, we report both per-epoch poisoned-row recall and cumulative recall through the attacked training interval.

\section{Results}

Tables~\ref{tab:mnist-results} and \ref{tab:har-results} summarize the MNIST and HAR results. On MNIST, \method\ reduces final ASR from 95.89\% without defense to 43.44\%, a 52.44-point reduction, while keeping clean accuracy within 0.11 percentage points of the clean VFL run. On HAR, \method\ reduces final ASR from 62.02\% without defense to 39.78\%, a 22.24-point reduction, while keeping clean accuracy within 0.44 percentage points of the clean VFL run. \method\ gives the lowest final and mean ASR on both datasets in these runs.

\begin{table}[t]
\centering
\caption{MNIST VFL results at epoch 10. Mean ASR is computed over epochs 4--10.}
\label{tab:mnist-results}
\resizebox{\columnwidth}{!}{%
\begin{tabular}{@{}lccc@{}}
\toprule
Method & Accuracy (\%) & Final ASR (\%) & Mean ASR (\%) \\
\midrule
Clean VFL & 93.04 & -- & -- \\
Poisoned, no defense & 92.71 & 95.89 & 89.13 \\
Dropout & 92.86 & 100.00 & 90.17 \\
Autoencoder & 92.32 & 83.44 & 62.33 \\
RPCA & 92.75 & 89.11 & 50.59 \\
\method & 92.93 & \textbf{43.44} & \textbf{23.16} \\
\bottomrule
\end{tabular}
}
\end{table}

\begin{table}[t]
\centering
\caption{Human Activity VFL results at epoch 15. Mean ASR is computed over epochs 4--15.}
\label{tab:har-results}
\resizebox{\columnwidth}{!}{%
\begin{tabular}{@{}lccc@{}}
\toprule
Method & Accuracy (\%) & Final ASR (\%) & Mean ASR (\%) \\
\midrule
Clean VFL & 88.26 & -- & -- \\
Poisoned, no defense & 87.14 & 62.02 & 75.16 \\
Dropout & 88.26 & 56.14 & 73.51 \\
Autoencoder & 85.71 & 77.23 & 67.46 \\
RPCA & 87.85 & 60.71 & 67.49 \\
\method & 87.82 & \textbf{39.78} & \textbf{62.59} \\
\bottomrule
\end{tabular}
}
\end{table}

\begin{figure}[t]
\centering
\includegraphics[width=\columnwidth]{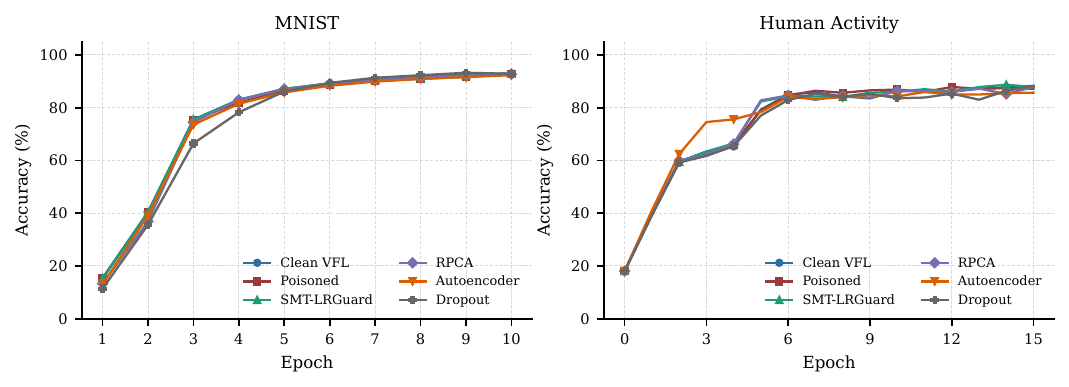}
\caption{Main task accuracy on MNIST and Human Activity.}
\label{fig:main-accuracy}
\end{figure}

\begin{figure}[t]
\centering
\includegraphics[width=\columnwidth]{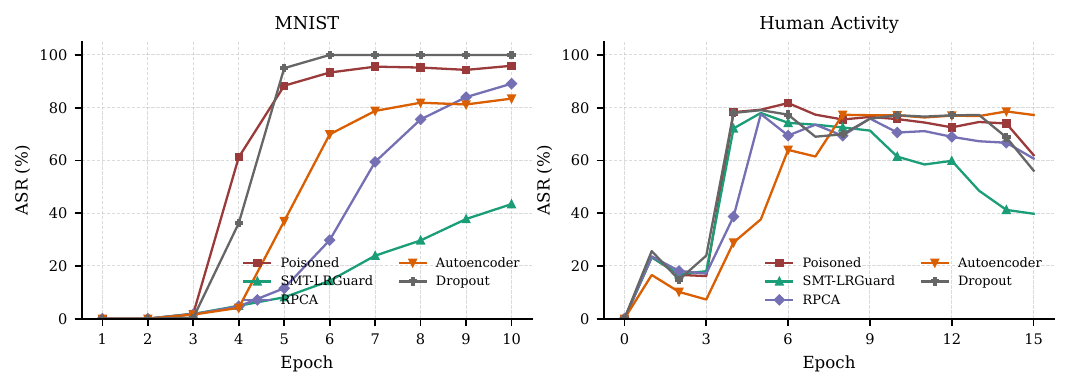}
\caption{Backdoor attack success rate (ASR) on MNIST and Human Activity.}
\label{fig:asr}
\end{figure}

\begin{figure}[t]
\centering
\includegraphics[width=\columnwidth]{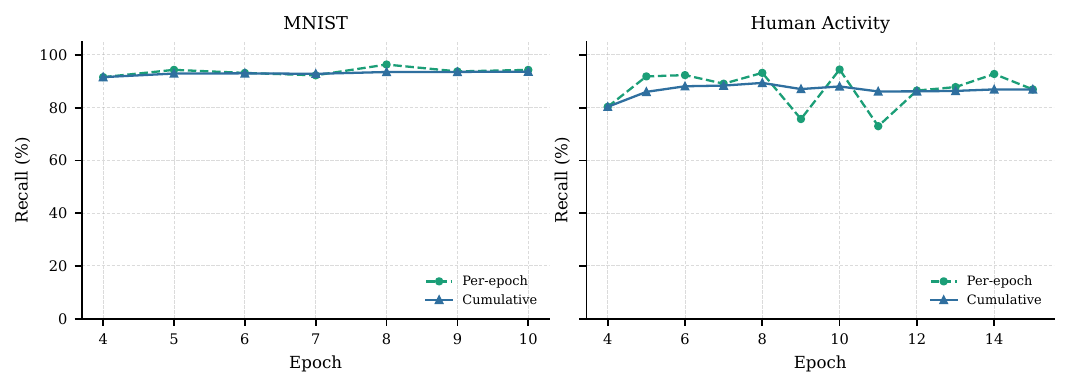}
\caption{Per-epoch and cumulative poisoned-row recall of \method\ during the attacked training interval.}
\label{fig:recall}
\end{figure}

Figures~\ref{fig:main-accuracy} and \ref{fig:asr} show that the attack can maintain normal main-task learning while driving high ASR, and that \method\ suppresses the backdoor in these runs. The complete perturb-and-project defense reduces final ASR by 52.44 percentage points on MNIST and 22.24 percentage points on HAR relative to poisoned training, while preserving accuracy within 0.44 percentage points of the corresponding clean run.

Figure~\ref{fig:recall} and Table~\ref{tab:recall} report both views of detection. MNIST per-epoch recall ranges from 91.58\% to 96.36\%, and its cumulative recall reaches 93.67\% by epoch 10. HAR per-epoch recall ranges from 72.99\% to 94.46\%, and its cumulative recall reaches 86.93\% by epoch 15. Thus, the complete support-search and scoring procedure detects most injected rows in the evaluated runs.

\begin{table}[t]
\centering
\caption{Per-epoch and cumulative poisoned-row recall for \method.}
\label{tab:recall}
\scriptsize
\begin{tabular}{@{}lrrr@{}}
\toprule
Dataset & Epoch & Per-epoch recall (\%) & Cumulative recall (\%) \\
\midrule
MNIST & 4  & 91.58 & 91.58 \\
       & 5  & 94.35 & 92.95 \\
       & 6  & 93.19 & 93.03 \\
       & 7  & 92.28 & 92.84 \\
       & 8  & 96.36 & 93.53 \\
       & 9  & 93.76 & 93.57 \\
       & 10 & 94.32 & 93.67 \\
\midrule
HAR    & 4  & 80.33 & 80.33 \\
       & 5  & 91.86 & 86.00 \\
       & 6  & 92.36 & 88.12 \\
       & 7  & 89.10 & 88.38 \\
       & 8  & 93.21 & 89.39 \\
       & 9  & 75.71 & 87.06 \\
       & 10 & 94.46 & 88.06 \\
       & 11 & 72.99 & 86.16 \\
       & 12 & 86.49 & 86.19 \\
       & 13 & 87.82 & 86.36 \\
       & 14 & 92.79 & 86.93 \\
       & 15 & 86.93 & 86.93 \\
\bottomrule
\end{tabular}
\end{table}

Missed poisoned rows can arise because the finite iteration limit $T$ stops before the best support is enumerated, because the rank model is approximate, or because coherence constraints exclude a useful candidate. A better candidate-generation heuristic could improve recall under the same computation budget by prioritizing supports likely to reduce the residual.

\section{Discussion}

\subsection{Why SMT Helps}
RPCA relaxes sparse corruption recovery into a continuous optimization problem, typically with entry-wise sparsity. VFL backdoors, however, are client-sample events: the corrupted unit is an uploaded embedding row. \method\ searches directly over row support variables. The SMT solver also makes it easy to add discrete constraints, such as a per-batch poisoning budget and coherence relationships among suspicious rows. This flexibility is useful in VFL, where system knowledge may be discrete: a defender may know that only a small number of clients or samples can be malicious in a batch.

\subsection{Cost and Deployment}
For MNIST, a batch size of 64 and six clients gives a stacked matrix with 384 rows and 64 columns; for HAR, the corresponding matrix has 384 rows and 32 columns. Each SMT candidate requires one SVD on the candidate-clean matrix; the implementation uses a fixed enumeration budget. This is suitable as a prototype or periodic defense. For larger deployments, practical extensions include running \method\ every few batches, warm-starting candidate constraints from previous detections, or using a cheap residual detector to preselect rows before SMT enumeration.

\subsection{Limitations}
The evaluation uses two datasets, fixed split patterns and trigger probabilities, one malicious client, and one recorded run per method; it therefore does not quantify variation across random seeds. It reports poisoned-row recall but not precision or the empirical false-alarm rate. The attacks are simulated in embedding space, which isolates the defense mechanism but does not cover all realistic VFL threats. The guarantees require a chosen rank that contains the benign subspace without absorbing the corruption, feasibility of the true support under the SMT constraints, and a positive residual margin. Adaptive attackers may keep triggers inside the benign subspace, violate this margin, or poison enough rows to alter the estimated subspace. The experiments also do not ablate the Gaussian and projection components; in the reported runs, $\tau$ is set to the trigger's scale. Future work should include repeated trials, additional VFL tasks, colluding and low-rank-aware attackers, ablations, and data-driven selection of $k$, $\lambda$, and $\tau$.

\section{Conclusion}

This paper presented \method, an SMT-guided low-rank defense for data poisoning in vertical federated learning. By modeling batch embeddings as a low-rank matrix with sparse row outliers, the method localizes suspicious client--sample pairs, repairs their embeddings through Gaussian perturbation followed by subspace projection, and isolates their client-side gradients. Under an explicit separation margin, the penalized residual score recovers the true support despite bounded noise; complementary bounds characterize subspace estimation, repair distortion, prediction stability, and gradient masking. In the reported MNIST and Human Activity runs, \method\ preserves clean accuracy, achieves the lowest final ASR among the evaluated defenses, and reaches final cumulative poisoned-row recall of 93.67\% and 86.93\%, respectively. These results support discrete support search with low-rank repair as a promising, but assumption-dependent, direction for robust VFL training.

\appendices
\section{Proof of Theorem~\ref{thm:support}}

Let $\mathcal{R}_r$ be the set of matrices of rank at most $r$. By the Eckart--Young theorem,
\begin{equation}
 \rho_r(A)=\inf_{Y\in\mathcal{R}_r}\|A-Y\|_F.
\end{equation}
Distance to any fixed set is $1$-Lipschitz, so for matrices $A$ and $D$ of the same size,
\begin{equation}
    |\rho_r(A+D)-\rho_r(A)|\leq\|D\|_F.
    \label{eq:lipschitz-tail}
\end{equation}
Indeed, the triangle inequality gives $\rho_r(A+D)\leq\rho_r(A)+\|D\|_F$, and exchanging $A$ and $A+D$ gives the reverse inequality.

The true support removes every nonzero row of $S$. Since $\operatorname{rank}(L)\leq r$, \eqref{eq:lipschitz-tail} yields
\begin{equation}
    \rho_r(X_{\bar\Omega})\leq\|E_{\bar\Omega}\|_F\leq\varepsilon.
    \label{eq:true-upper}
\end{equation}
Fix $I\in\mathcal{F}$ and set
\begin{equation}
    a=|\Omega\setminus I|,\qquad b=|I\setminus\Omega|.
\end{equation}
If $a\geq1$, the margin definition and \eqref{eq:lipschitz-tail} imply
\begin{equation}
    \rho_r(X_{\bar I})
    \geq \rho_r(X^0_{\bar I})-\varepsilon
    \geq \gamma a-\varepsilon.
\end{equation}
Because $|I|-|\Omega|=b-a$, combining this bound with \eqref{eq:true-upper} gives
\begin{equation}
\begin{split}
 \mathcal{L}_\lambda(I)-\mathcal{L}_\lambda(\Omega)
 &\geq \gamma a-2\varepsilon+\lambda(b-a)\\
 &= (\gamma-\lambda)a+\lambda b-2\varepsilon>0,
\end{split}
\end{equation}
where the last inequality follows from $a\geq1$ and $\lambda<\gamma-2\varepsilon$.

It remains to consider $a=0$ and $I\neq\Omega$. Then $I$ is a strict superset of $\Omega$, so $b\geq1$. Using only nonnegativity of $\rho_r$ and \eqref{eq:true-upper},
\begin{equation}
 \mathcal{L}_\lambda(I)-\mathcal{L}_\lambda(\Omega)
 \geq \lambda b-\varepsilon>0
\end{equation}
because $\lambda>\varepsilon$. Thus every feasible $I\neq\Omega$ has strictly larger score, proving uniqueness. Setting $\varepsilon=0$ gives the stated noiseless interval. \hfill$\square$

\section{Proof of Corollary~\ref{cor:benign}}

For a benign batch, \eqref{eq:lipschitz-tail} and $\operatorname{rank}(L)\leq r$ give $\mathcal L_\lambda(\emptyset)=\rho_r(L+E)\leq\varepsilon$. Every nonempty $I$ satisfies $\mathcal L_\lambda(I)\geq\lambda|I|\geq\lambda>\varepsilon$, so the empty support is the unique minimizer. \hfill$\square$

\section{Proof of Corollary~\ref{cor:smt}}

After a feasible assignment is evaluated, its blocking clause is false only on that complete assignment. Consequently, every subsequent satisfying assignment represents a different support. The empty support is evaluated at initialization, and there are at most $\sum_{j=1}^{k}\binom{n}{j}$ nonempty supports satisfying the cardinality bound. Exhaustive enumeration therefore evaluates every member of $\mathcal{F}$. Theorem~\ref{thm:support} makes $\Omega$ the unique best member; moreover, once $\Omega$ has been evaluated, no later candidate can replace it. \hfill$\square$

\section{Proof of Theorem~\ref{thm:repair}}

Write $A=L_{\bar\Omega}$, $D=E_{\bar\Omega}$, and $B=A+D=X_{\bar\Omega}$. Since $\widehat P$ is the top-$r$ right-singular projector of $B$ and $A$ has rank $r$, Weyl's inequality gives
\begin{equation}
 \|B(I_d-\widehat P)\|_2=\sigma_{r+1}(B)\leq\|D\|_2=q.
\end{equation}
Consequently,
\begin{equation}
 \|A(I_d-\widehat P)\|_2
 \leq\|B(I_d-\widehat P)\|_2+\|D(I_d-\widehat P)\|_2
 \leq2q.
\end{equation}
Because $A=AP$ and the smallest nonzero singular value of $A$ is $\sigma_r(A)$,
\begin{equation}
 \sigma_r(A)\|P(I_d-\widehat P)\|_2
 \leq\|A(I_d-\widehat P)\|_2.
\end{equation}
The two projectors have the same rank, so their largest-principal-angle identity gives $\|P-\widehat P\|_2=\|P(I_d-\widehat P)\|_2\leq2q/\sigma_r(A)$. Orthogonal projectors of equal rank also satisfy $\|P-\widehat P\|_2\leq1$, proving \eqref{eq:subspace-bound}.

Next, because $\widehat P$ is an orthogonal projector, \eqref{eq:repair} gives
\begin{equation}
    \hat x_i(I_d-\widehat P)
    =(x_i+\epsilon_i)\widehat P(I_d-\widehat P)=0.
\end{equation}
Using $l_iP=l_i$ and $x_i=l_i+s_i+e_i$, we have
\begin{equation}
 \hat x_i-l_i
 =l_i(\widehat P-P)+(s_i+e_i)\widehat P
   +\epsilon_i\widehat P.
 \label{eq:repair-decomposition}
\end{equation}
The deterministic terms satisfy
\begin{equation}
\begin{split}
 \|l_i(\widehat P-P)\|_2&\leq\eta\|l_i\|_2,\\
 \|s_i\widehat P\|_2
 &\leq\|s_iP\|_2+\eta\|s_i\|_2,\\
 \|e_i\widehat P\|_2&\leq\|e_i\|_2.
\end{split}
\end{equation}
Since $\widehat P$ has rank $r$, $\epsilon_i\widehat P$ has the same Euclidean norm in distribution as $\tau g$ for $g\sim\mathcal{N}(0,I_r)$. Gaussian norm concentration gives
\begin{equation}
 \Pr\!\left[
 \|\epsilon_i\widehat P\|_2
 \leq\tau\!\left(\sqrt r+\sqrt{2\log(1/\delta)}\right)
 \right]\geq1-\delta.
\end{equation}
Applying these inequalities to \eqref{eq:repair-decomposition} proves \eqref{eq:repair-bound}.

Finally, if $\widehat P=P$ and $e_i=0$, then \eqref{eq:repair-decomposition} reduces to $s_iP+\epsilon_iP$. The Gaussian term is zero mean and has expected squared norm $\tau^2\operatorname{tr}(P)=\tau^2r$, so
\begin{equation}
 \mathbb{E}\|\hat x_i-l_i\|_2^2
 =\|s_iP\|_2^2+\tau^2r.
\end{equation}
When $s_iP=0$, this is the claimed identity, and setting $\tau=0$ gives exact recovery. \hfill$\square$

\section{Proof of Corollary~\ref{cor:prediction}}

For every $c\neq y_i$, Lipschitz continuity gives
\begin{equation}
\begin{split}
 G_{y_i}(\hat u_i)-G_c(\hat u_i)
 \geq{}&G_{y_i}(u_i)-G_c(u_i)\\
 &-2K\|\hat u_i-u_i\|_2
 >m_i-m_i=0.
\end{split}
\end{equation}
Thus logit $y_i$ remains strictly larger than every competing logit. \hfill$\square$

\IEEEtriggeratref{9}
\bibliographystyle{IEEEtran}
\bibliography{references}

\end{document}